\documentclass[aps,pra,reprint,superscriptaddress,amsmath,amssymb]{revtex4-2}

\usepackage{graphicx}

\usepackage{xcolor}

\begin{document}

\title{Defining the Effective Length of Bloch Waves via the Uncertainty Principle}

\author{Kliment V. Semushev}
\affiliation{School of Physics and Engineering, ITMO University, St Petersburg 197101, Russia}

\author{Zhibzema E. Munkueva}
\affiliation{Institute of Automation and Electrometry of the SB RAS, Novosibirsk 630090, Russia}

\author{Ekaterina E. Maslova}
\affiliation{School of Physics and Engineering, ITMO University, St Petersburg 197101, Russia}

\author{Sergey A. Babin}
\affiliation{Institute of Automation and Electrometry of the SB RAS, Novosibirsk 630090, Russia}
\affiliation{Novosibirsk State University, Novosibirsk 630090, Russia}

\author{Alexander V. Dostovalov}
\affiliation{Institute of Automation and Electrometry of the SB RAS, Novosibirsk 630090, Russia}
\affiliation{Novosibirsk State University, Novosibirsk 630090, Russia}

\author{Mikhail V. Rybin}
\email[Contact author: ]{m.rybin@metalab.ifmo.ru}
\affiliation{School of Physics and Engineering, ITMO University, St Petersburg 197101, Russia}
\affiliation{Ioffe Institute, St Petersburg 194021, Russia}

\date{\today}

\begin{abstract}
%Understanding how finite system size constrains collective wave states in periodic media is a fundamental challenge in modern photonics. In this work, we demonstrate that the conventional application of the Bloch theorem introduces inaccuracies when modeling the optical responses of realistic, bounded structures. By leveraging the uncertainty principle alongside Fourier analysis, we establish a quantitative criterion that dictates the limits of Bloch-wave formation, directly linking momentum uncertainty to the merging of distinct photonic bandgaps. We evaluate this framework across two contrasting regimes: a high-contrast photonic crystal configuration and a low-contrast fiber Bragg grating system. Rigorous transfer-matrix simulations reveal that as structural dimensions shrink below a critical effective length, enhanced momentum uncertainty fundamentally reshapes the underlying band structure. Finally, we provide direct experimental validation for the low-contrast regime using position-synchronized grating inscription. By bridging idealized wave theory with practical design constraints, our findings offer an intuitive, predictive tool essential for engineering advanced finite, gradient, and non-uniform photonic devices.

The Bloch theorem underlies the physics of periodic media, yet real photonic structures are finite. Employing the uncertainty principle and Fourier analysis, we define the effective length of Bloch waves: below it, momentum uncertainty broadens band edges until photonic bandgaps merge. A closed-form criterion captures this crossover, verified by transfer-matrix simulations in high-contrast photonic crystals and in low-contrast fiber Bragg gratings, and confirmed experimentally in the latter by grating inscription, {yielding a design rule for finite, gradient, and non-uniform photonic devices.}
% remove overclaim of metasurfaces/aperiodic design rules: R1 #2
\end{abstract}
 
\maketitle

%%%%%%%%%%%%%%%%%%%%%%%%%%  body  %%%%%%%%%%%%%%%%%%%%%%%%%%
%\section{Introduction}

%\section{Introduction}\label{sec:intro}
Although originating in quantum mechanics, the uncertainty principle~\cite{heisenberg1927, kennard1927, weyl1928} is fundamentally a wave phenomenon that also governs classical wave propagation in photonic structures. It manifests as an inherent trade-off: spatial localization of a wave packet restricts the precision with which its wavelength or wavevector can be defined, and vice versa~\cite{hecht2016}. In finite photonic systems, the physical size imposes a coordinate uncertainty $\Delta x$, which the uncertainty principle translates into a wavevector uncertainty $\Delta k$. Through the dispersion relation, this leads to frequency broadening and a modified band structure, thereby limiting the formation of Bloch modes~\cite{brossel2003, Overvig2022, hoang2025collective, chen2022analytical}. Thus, the finite nature of real photonic structures directly translates the uncertainty principle into observable optical effects, underscoring the importance of this principle for many practical applications.

In metasurfaces, the distinction between local and nonlocal modes offers a useful parallel to finite-size effects in periodic photonic systems~\cite{Overvig2022, Song2021non}. Local metasurfaces respond primarily through individual meta-atoms, yielding confined states with tightly coupled spectral and spatial properties~\cite{Yu2014, Kildishev2013}. In contrast, nonlocal metasurfaces rely on spatially extended resonances spanning multiple unit cells. Typically realized through diffractive coupling to quasi-bound states in the continuum, these resonances yield ultrasharp Fano profiles~\cite{Overvig2022, Song2021non} and enable partial decoupling of spatial and spectral control. These nonlocal resonances are inherently sensitive to long-range coherence, making them strongly dependent on structural size and imperfections~\cite{Monticone2016, Koshelev2018}. This sensitivity closely resembles the physics of Bloch waves in finite photonic crystals (PCs) and gratings, where truncated system dimensions broaden the wavevector uncertainty and alter band structure formation~\cite{chen2022analytical, hoang2025collective}.

From a practical standpoint, this interplay between structural size and the wave state formation becomes especially complex in spatially inhomogeneous systems, such as gradient metasurfaces with spatially varying properties and variable-period (chirped) photonic structures. In these platforms, spatial inhomogeneity fundamentally breaks translational symmetry. While in strictly periodic media the coordinate uncertainty $\Delta x$ is bounded by the physical size of the structure, aperiodic gradients and local parameter variations introduce a dynamic constraint on wave propagation. As the local period or meta-atom properties shift across different regions, the resonance conditions continuously change, causing nonlocal waves to decouple from the structure long before reaching its physical edges. Consequently, standard finite-size scaling and conventional coupled-mode theories do not directly capture the spectral broadening, bandgap merging, and spatial decay of collective modes in such gradient media~\cite{hasan2018, passaro2002, martorell2011, botey2010, lourtioz2005, rigal2018}. Resolving how the uncertainty principle defines the boundaries of these shifting collective states remains a critical challenge for designing advanced non-uniform optics.

In this Letter, we introduce a theoretical framework that utilizes the uncertainty principle to define and evaluate the effective length of Bloch-like waves in spatially non-uniform media. Applying this approach to a one-dimensional system within the two-wave approximation, we derive a closed-form analytical model that maps how local coordinate uncertainty dictates global spectral features. We validate our theory against rigorous transfer-matrix calculations and provide direct experimental verification using periodic fiber Bragg gratings with tailored structural profiles. Our results establish an intuitive tool {for predicting and exploiting finite-size and nonlocal effects relevant to modern aperiodic photonics and gradient metasurfaces.}
% Narrow "predicting and exploiting finite-size and nonlocal effects relevant to modern aperiodic photonics and gradient metasurfaces" → keep nonlocal/gradient metasurfaces explicitly as conceptual motivation / analogy, not something modeled here. -- R1 #2

%\section{Results and Discussion}

We consider two periodic systems A and B, each comprising alternating layers with permittivities $\varepsilon_1$ and $\varepsilon_2$. The layer thickness is $d_A$ for A and $d_B$ for B. The reflection spectra of such systems are known to display peaks caused by the bandgaps. However, the peak arises only when the number of layers is sufficiently large; it becomes broad and decays for systems of only a few layers. We heuristically assume that the Bloch wave has an effective length $l$. A low layer number implies a small system size, which restricts the spatial extent of the wave, i.e., decreases $\Delta x$, and thereby produces an uncertainty $\Delta k$ in the wavevector. 

\begin{figure}
  \centering
  \includegraphics[width=\linewidth]{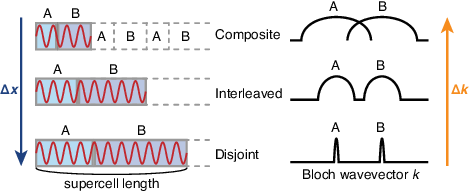}
  \caption{Schematic illustration of the effective length of Bloch waves relative to the size of the periodic regions and the resulting regimes.
  }
  \label{fig:scheme}
\end{figure}

Although stand-alone systems are of interest, many practical applications require larger structures whose properties change in space. We consider {a stack of successive systems ABABAB.} % why an ABAB superstructure is used instead of a single uniform grating: shrinking a single uniform grating only weakens/broadens one stopband monotonically with no sharp threshold, whereas alternating A and B gives a self-referenced topological signature (coalescence of two gaps into one averaged gap) that directly exposes l
Such a superstructure is the simplest model of a medium whose properties change in space. The number of periods $m$ in each system defines the length $L_{A,B}=2d_{A,B}m$. Keeping the total layer number of the superstructure fixed, we analyze the spectra when $m$ is decreased. We expect two limiting regimes: long systems with $L\gg l$ and short systems with $L\ll l$, as illustrated in Fig.~\ref{fig:scheme}. The long-system regime produces spectra with two distinct peaks at the frequencies associated with the independent systems A and B. For the short-system regime we expect a peak at an averaged frequency similar to the motional narrowing effect~\cite{Whittaker1996MotionalNarrowing}. 
There is also an interleaved regime between these two limits.

\begin{figure}
  \centering
  \includegraphics[width=\linewidth]{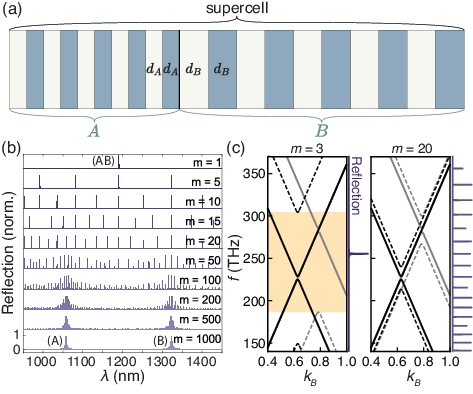}
  \caption{(a)~The supercell composed of $m$ periods of A and $m$ periods of B. (b)~Reflection spectra for various $m$ (labeled on each curve) at a fixed total layer number $N=10\,000$ (except $N=9990$ for $m=15$). Curves are vertically offset for clarity.
  (c)~Band diagrams ($f$ vs. Bloch wavevector $k_B$) for $m = 3$ (left) and $m = 20$ (right). Solid gray/black: ideal infinite crystals A, B; dashed: band edges broadened by the finite-size momentum uncertainty $\Delta k$, which grows as $m$ falls. At $m = 3$ the broadened gaps overlap (shaded in orange), merging the two reflection peaks; at $m = 20$ they stay separate, although the reflection spectrum still shows the multi-peak structure of the interleaved regime. Violet lines (right of each subpanel): corresponding reflection spectra.}
  \label{fig:reflTM}
\end{figure}

Figure~\ref{fig:reflTM}~(b) shows the evolution of the reflection spectrum with decreasing system length parameter $m$. The simulations were performed by the rigorous transfer-matrix method using $d_A=200$~nm, $d_B=250$~nm and $\varepsilon_1=1.7$, $\varepsilon_2=1.8$. Systems A and B have their fundamental bandgaps at 1060~nm %1058
and 1320~nm, %1323
respectively, with a difference of about 260~nm. 

For the long systems the reflection spectra exhibit a pair of peaks at the wavelengths of the fundamental bandgaps of the two systems A and B. The peaks are labeled accordingly in Fig.~\ref{fig:reflTM}~(b). When $m$ decreases, both peaks decrease in intensity and essentially degrade for $m$ less than 200. If we start the analysis from the opposite case, that is, the short-length regime at $m=1$, we find a peak at 1190~nm in between, labeled AB. When $m$ increases, the peak decreases in intensity and finally disappears for $m$ exceeding 100.

To understand the evolution of these peaks, we recall the Heisenberg uncertainty relation $\Delta x\Delta k \geq 1/2$, which is fundamental for waves of any nature. To illustrate it, let us consider a plane wave characterized by the wavenumber $k$ (spatial frequency). Since the plane wave extends infinitely in space, its position $x$ is delocalized; that is, zero uncertainty in $k$ corresponds to infinite uncertainty in $x$. Conversely, a vanishing spatial localization length $\Delta x \to 0$ eliminates periodicity and makes $k$ infinitely uncertain.

The interplay between spatial {confinement} and momentum uncertainty is clearly seen in Fig.~\ref{fig:reflTM}~(b). Varying the number of periods $m$ tunes the length of each region, sweeping it through the effective length $l$ postulated above. The spectra reveal three regimes: (i) small $m$ (a few periods): each region is much shorter than the effective length of the Bloch wave; the wave therefore extends over several A and B regions and experiences an averaged structure, which corresponds to a large uncertainty in $k$-space; (ii) intermediate $m$ (tens of periods), an interleaved regime characterized by a complex, multi-peak reflection spectrum that corresponds to the effective length of the Bloch wave being comparable to the length of each of the A and B regions; and (iii) large $m$ (hundreds of periods), where the structure is disjoint and two distinct reflection peaks correspond solely to PCs A and B, indicating independent formation of Bloch waves in each region.

These regimes are also evident in the band diagrams, which provide a complementary momentum-space view [Fig.~\ref{fig:reflTM}~(c)]. Solid gray and black curves show the ideal, infinite PCs A and B with well-defined stop bands; dashed curves of the same colors illustrate the broadening introduced by the finite size of A and B. For small $m$ (a few periods), the $k$-space spread is so large that the broadened gaps overlap (orange shading), consistent with the single, broadened reflection band. For intermediate $m$ (tens of periods), the broadened edges interleave but do not fully merge, producing multiple narrow features. For large $m$ (hundreds of periods), the broadening becomes negligible on the scale of the gap separation and the two stop bands remain distinct, matching the two clean peaks in the spectra.

To evaluate the effective length, we analyze the band diagrams shown in Fig.~\ref{fig:reflTM}~(c). The well-defined bandgaps of infinite structures A and B can be obtained by solving the wave equation for the magnetic field via the plane-wave method. Within the two-wave approximation, the bandgap width is determined analytically, and the effect of a finite length can then be accounted for as a broadening in $k$-space. A finite PC can be represented as an infinite periodic modulation truncated by a rectangular window function, and the Fourier transform of this window is a sinc profile. It reflects the uncertainty principle: the sharper the {confinement} in real space, the broader the distribution in $k$-space. The main lobe of the sinc function effectively quantifies the expansion of the photonic band edges. For a structure of length $L$, the half-width of this main lobe gives $\Delta k = \pi/L$. Once this uncertainty becomes large enough to cover the spectral distance between bandgaps, as illustrated in Fig.~\ref{fig:reflTM}~(c), we obtain the effective length of Bloch waves
\begin{equation}
\begin{array}{ll}
 l \approx& \frac{(n_1+n_2)(d_A+d_B)}{4}\\
 &\times\left(q\,\frac{d_B-d_A}{d_A+d_B}-\frac{1}{2\pi\sqrt{2}}\frac{(n_1+n_2)(n_2^2-n_1^2)}{n_1n_2\sqrt{n_1^2+n_2^2}}\right)^{-1},\label{eq:lf}
 \end{array}
\end{equation}
where $n_{1,2}=\sqrt{\varepsilon_{1,2}}$ are the layer refractive indices, and $q$ is the order of the bandgap involved: the $q$-th gaps are centered at $k_{A,B}^{(q)}=\pi q/(2d_{A,B})$, so their separation in reciprocal space grows with $q$.
This equation with $q=1$ provides us with the value $l=2917~\text{nm}$, which corresponds to $m=10$, consistent with the reflection spectra evolution shown in Fig.~\ref{fig:reflTM}~(b). Note that the peak intensities in Fig.~\ref{fig:reflTM}~(b) evolve gradually over a wide range of $m$; Eq.~(\ref{eq:lf}) marks the point where the broadened gaps merge rather than where the individual peaks vanish.

\begin{figure}
    \centering
    \includegraphics[width=\linewidth]{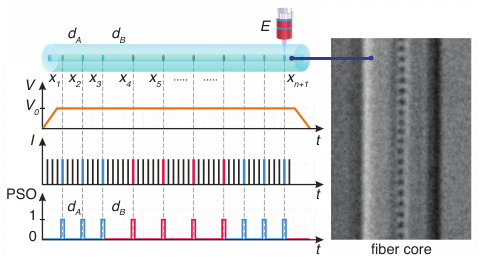}
    \caption{Scheme of the PSO-assisted FBG inscription technique (right: optical image of the inscribed FBG).}
    \label{fig:fiber-inscription}
\end{figure}

To verify the obtained results, we carried out an experiment using the point-by-point femtosecond laser inscription technique to fabricate fiber Bragg gratings (FBGs) with various $m$. The nonlinear absorption of fs-laser pulses induces a local refractive index change inside the core of a single-mode fiber. The experimental setup, described in detail elsewhere~\cite{dostovalov2016}, employed a Corning SMF-28e fiber translated by a high-precision Aerotech ABL1000 linear translation stage. The laser pulses with an energy of 1~\textmu J were focused into the fiber core using a 50$\times$ microscope objective with a numerical aperture of 0.65. We implemented a position-synchronized inscription method, which enables precise spatial control of the refractive index modulation region. This approach uses the position-synchronized output (PSO) of the motion controller, which gates the femtosecond laser (76~MHz repetition rate) in real time using encoder feedback from the translation stage moving at a constant speed. As shown in Fig.~\ref{fig:fiber-inscription}, a sequence of laser-illuminated positions [$x_1, x_2, x_3, x_4, x_5, \dots, x_{n+1}$] is generated from the desired grating period array [$d_A, \dots, d_A, d_B,\dots$], where each $d_i = x_{i+1} - x_i$ defines the incremental spacing along the fiber in encoder counts (500\,000 counts/mm resolution, which corresponds to a minimum step of 2~nm). This array is uploaded into the Aerotech controller, which produces synchronized digital trigger signals to the laser shutter (0: closed state, 1: open state), thereby determining each individual grating pitch. The reflection spectra of the fabricated FBGs were measured using a Yokogawa AQ6370 optical spectrum analyzer with a superluminescent diode source.

\begin{figure*}
    \centering
    \includegraphics[width=\linewidth]{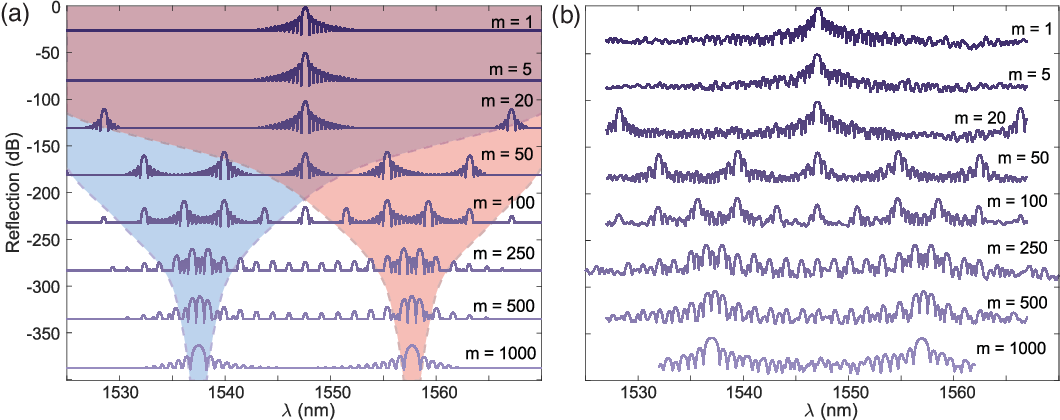}
    \caption{Fiber Bragg gratings: (a) numerical reflection spectra for different numbers $m$ of periods in each section (curves are vertically offset for clarity; blue and red shading marks the uncertainty-broadened extent of the two bandgaps, which touch at the critical $m \approx 76$); (b) experimental reflection spectra for different numbers $m$ of periods in each section.}
    \label{fig:fiber-spectra}
\end{figure*}

The two sections were inscribed with periods $d_A=1063$~nm and $d_B=1077$~nm, placing the second-order ($q=2$) bandgaps at 1537.5~nm and 1557.7~nm in the telecom band [Fig.~\ref{fig:fiber-spectra}~(b)]. For small $m$, the response is dominated by a single, broadened bandgap, while at larger $m$ the spectrum splits into two distinct features corresponding to PCs A and B in accordance with the prediction based on the Heisenberg uncertainty principle for the effective length of the Bloch waves. Equation (\ref{eq:lf}) predicts the effective length $l=118.6$~\textmu m corresponding to $m=76$. Numerical simulations of the reflection spectra, presented in Fig.~\ref{fig:fiber-spectra}~(a), reproduce these experimental observations and show good agreement. The simulations reveal a single pronounced bandgap for $m < 50$, while for $m > 250$, two distinct bandgaps emerge. Our estimate of the critical $m$ lies within this interval and aligns with the experimental results.

%\section{Discussion}

Our findings reveal fundamental limitations in applying the Bloch theorem to finite photonic systems. Although traditional infinite-periodicity models predict two distinct bandgaps for such superstructures, we demonstrate that systems below a critical size---as analytically derived in Eq.~(\ref{eq:lf})---exhibit merged bandgaps driven by momentum uncertainty. This effect has immediate consequences for photonic device engineering, particularly in sensor miniaturization, where finite-size constraints can unintentionally broaden reflection spectra and degrade key performance metrics.

Our simplified Fourier-based analysis locates the crossover correctly in both cases, but it does not capture how gradual that crossover is: in the FBG system the transition extends over $m = 50$--$250$, whereas the rectangular window used for the field envelope yields a single critical value. Two approximations are responsible. The window is abrupt, whereas the field decays smoothly across the section boundary; and the two-wave approximation keeps a single Fourier harmonic of the modulation, whereas point-by-point inscription writes strongly localized index modifications. The second-order ($q = 2$) gap used here exists only by virtue of those higher harmonics. Future theoretical models should incorporate more realistic field distributions, such as Gaussian or exponentially tapered envelopes, to more accurately capture the nuances of bandgap formation in finite periodic gratings.

It is worth noting that a similar physical effect has been recently reported in laser cavities based on arrays of FBGs with slightly detuned periods, femtosecond-inscribed into individual cores of active multicore fibers~\cite{kuznetsov2023spectrum, kuznetsov2025}. Although a more complex physical mechanism dictates the dynamics of such dissipative systems, the underlying wave interactions share a common nature. Under strong optical coupling between core modes, the laser supermodes lase at a single wavelength corresponding to the geometric mean of the individual FBG wavelengths. In this multi-dimensional configuration, the multicore fiber supermodes interact with all FBGs in the array simultaneously, making this behavior closely analogous to light interaction with a superstructured FBG in the one-dimensional case.

Beyond these fundamental considerations, our results open new avenues for device optimization. The controlled manipulation of bandgap merging through structural sizing could enable novel FBG designs with tailorable, broadband reflection characteristics. Moreover, the $k$-space broadening inherent to finite systems may enhance nonlinear optical interactions in nanophotonic arrays, suggesting promising opportunities for efficient frequency conversion in subwavelength structures. Although our current framework focuses on one-dimensional systems, expanding this methodology to two- and three-dimensional architectures would further broaden its applicability to integrated photonic circuits and advanced metamaterials.

The practical implications of this work are particularly relevant for the rapidly growing field of compact photonic sensors. By quantifying the relationship between structural dimensions and bandgap formation, we provide explicit design guidelines for maintaining target optical properties in miniaturized devices. This approach effectively bridges the gap between theoretical photonics and engineering applications, where finite-size effects are frequently dismissed as negligible perturbations rather than addressed as fundamental design constraints.

%\section{Conclusions}

In conclusion, we have demonstrated that finite system dimensions fundamentally alter Bloch-wave formation in periodic photonic structures. By linking momentum uncertainty directly to bandgap merging, we have established a quantitative criterion that holds true across both high- and low-contrast regimes. Specifically, bandgaps in high-contrast photonic crystal models merge below $m \approx 10$, whereas low-contrast FBG systems require 
on the order of a hundred periods ($m\sim 10^2$) to maintain distinct gaps. 
These theoretical predictions were corroborated by rigorous numerical simulations and validated experimentally for the low-contrast case. The execution of these experiments was enabled by a position-synchronized FBG inscription method, which ensured the precise placement of structural elements. Ultimately, this work offers a powerful predictive tool for bandgap engineering in finite photonic devices, aligning idealized wave theory with real-world physical constraints and providing a clear path for future multi-dimensional extensions.

\begin{acknowledgments}
Theoretical studies were supported by the Russian Science Foundation (Project 25-12-00213). The experimental part on FBG inscription was supported by the Russian Science Foundation (Project 21-72-30024-P).
\end{acknowledgments}

% References
%\bibliography{Uncertainty}

\end{document}